\ifx\XeTeXversion\undefined\pdfoutput=1\fi
\documentclass[10pt,twocolumn]{article}

\usepackage[letterpaper,top=0.73in,bottom=0.76in,left=0.67in,right=0.67in,columnsep=0.24in]{geometry}
\usepackage[T1]{fontenc}
\usepackage[utf8]{inputenc}
\usepackage{newtxtext,newtxmath}
\usepackage{microtype}
\usepackage{amsmath,mathtools}
\usepackage{booktabs,multirow,tabularx,array}
\usepackage{xcolor}
\usepackage{tikz}
\usetikzlibrary{arrows.meta,positioning,shapes.geometric,calc,fit,backgrounds}
\usepackage{pgfplots}
\pgfplotsset{compat=1.18}
\usepackage[font=small,labelfont=bf]{caption}
\usepackage{enumitem}
\setlist[itemize]{itemsep=1.5pt,topsep=3pt,parsep=0pt,leftmargin=1.35em}
\setlist[enumerate]{itemsep=1.5pt,topsep=3pt,parsep=0pt,leftmargin=1.5em}
\let\oldthebibliography\thebibliography
\renewcommand{\thebibliography}[1]{\oldthebibliography{#1}\setlength{\itemsep}{1.5pt}\setlength{\parskip}{0pt}}
\usepackage{cite}
\usepackage[hidelinks]{hyperref}
\usepackage{url}

\definecolor{navy}{RGB}{24,58,108}
\definecolor{tealaccent}{RGB}{18,118,130}
\definecolor{warmorange}{RGB}{204,88,28}
\definecolor{slate}{RGB}{82,94,110}
\definecolor{softblue}{RGB}{236,243,252}
\definecolor{softteal}{RGB}{234,247,246}
\definecolor{softgray}{RGB}{245,246,248}

\hypersetup{
  pdftitle={Sub-Millisecond Causal Transformer Reranking for Mobile Pinyin Input},
  pdfauthor={Mike Sun},
  colorlinks=true,
  linkcolor=navy,
  citecolor=navy,
  urlcolor=navy
}

\title{\Large\bfseries Sub-Millisecond Causal Transformer Reranking\\for Mobile Pinyin Input}

\author{
  \textbf{Mike Sun}\\[3pt]
  Acti Team\\[2pt]
  \texttt{https://openacti.com}
}

\date{}

\begin{document}
\maketitle

\begin{abstract}
Causal character language models resolve homophone ambiguity in Pinyin and 9-key T9 input much better than $n$-gram backoff tables, but they are difficult to deploy inside a mobile keyboard extension: general-purpose neural runtimes allocate tens of megabytes of dirty heap, and scoring $K$ multi-character candidates over a $10^4$-character vocabulary spends roughly half its time in the output softmax and the rest repeating projections over shared prefixes. We describe a standalone C++17 and ARM NEON reranker over read-only \texttt{mmap} weights that scores candidate pools in $0.14\text{ ms}$ median per-keystroke latency ($0.29\text{ ms}$ end-to-end) using $338\text{ KiB}$ of neural heap. A small $\log Z$ regression head replaces the vocabulary-wide softmax with one quantized row dot product per character, while committed left-context \texttt{KV} states persist across keystrokes and candidate prefixes fold into a bounded breadth-first tree evaluated in one \texttt{INT8} \texttt{GEMM} call. On a contrastive polysemous disambiguation set, causal reranking improves Top-1 accuracy over an equal-budget dual-encoder neural hybrid by $21.37$ percentage points. In a separate lattice ablation, isolating exact and fault-tolerant Viterbi buckets reduces clean-phrase false corrections by $88.9\%$.
\end{abstract}

\section{Introduction}
\label{sec:intro}

Typing Chinese on a phone turns an unspaced key stream into logographic text under heavy homophone ambiguity~\cite{chen2000pinyin,goodman2002soft}. On 26-key full Pinyin or double-Pinyin (\emph{Shuangpin}), a single syllable routinely maps to dozens of characters; on a 9-key T9 keypad, each digit press also fans out across three or four letters before syllable boundaries are even known. Local $n$-gram lattices~\cite{heafield2011kenlm} handle common collocations quickly through $O(1)$ table lookups, yet often misrank homophones that have comparable bigram counts and only diverge given a verb or topic several words earlier in the clause.

Autoregressive Transformers~\cite{vaswani2017attention} resolve many of those ranking errors offline~\cite{tan2022pinyingpt}, yet deploying one inside a third-party mobile keyboard faces tight process constraints. On modern mobile operating systems, a keyboard runs as an out-of-process sandboxed extension under low kernel dirty-memory limits (typically a few tens of megabytes); deserializing a large lexicon onto the heap or initializing a general-purpose neural runtime arena risks process termination under memory pressure. Because idle extensions are reclaimed frequently in the background, we target cold-start mounting well within a $16.6\text{ ms}$ UI frame and sub-millisecond single-core CPU latency per keystroke without contending for host GPU queues or transmitting uncommitted keystrokes over the network.

Even after quantizing weights to \texttt{INT8}~\cite{jacob2018quantization}, scoring $K$ multi-character lattice candidates $c^{(1)}_{1:L_1}, \dots, c^{(K)}_{1:L_K}$ with a character Transformer hits two concrete bottlenecks. First, exact autoregressive probabilities $\log P(c_t \mid C_{\text{left}}, c_{<t})$ require multiplying every hidden state against all $|V|$ rows of the output matrix ($|V| \sim 10^4$) and summing $|V|$ exponentials for $\log Z(\mathbf{h}_t)$. Second, scoring $K$ candidates one by one re-runs identical layer projections over the already committed left context $C_{\text{left}}$ and over onset characters shared across candidates, issuing dozens of memory-bandwidth-bound matrix-vector (\texttt{GEMV}) calls per keystroke.

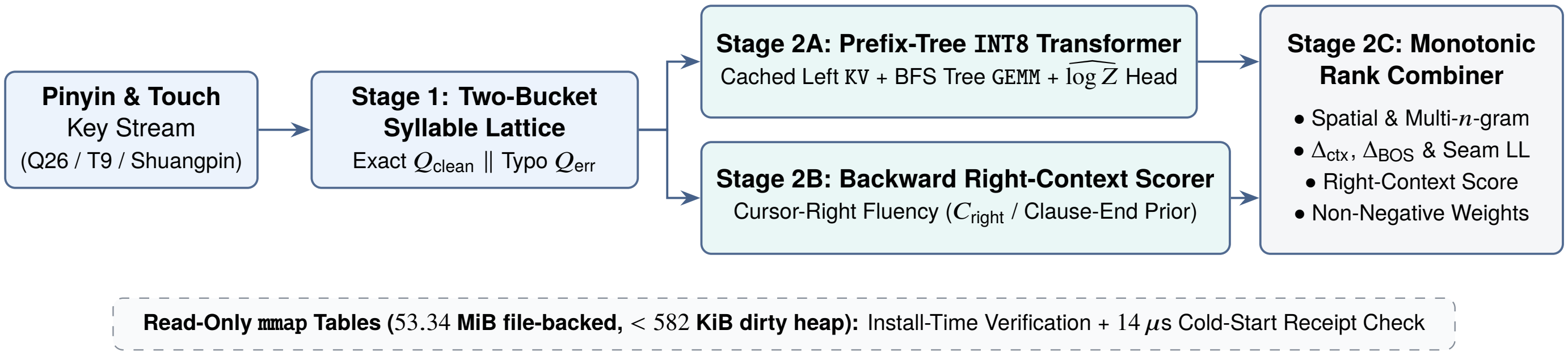
\begin{figure*}[t]
\centering
\resizebox{\textwidth}{!}{%
\begin{tikzpicture}[
    font=\footnotesize\sffamily,
    box/.style={draw=navy!75, rounded corners=3pt, line width=0.65pt, align=center, inner sep=4.5pt},
    stage/.style={box, fill=softblue, minimum height=1.18cm},
    neural/.style={box, fill=softteal, minimum height=1.18cm},
    guard/.style={box, fill=softgray, minimum height=1.18cm},
    arr/.style={-{Stealth[length=2.1mm,width=1.6mm]}, line width=0.65pt, draw=navy!80}
]
  \node[stage, minimum width=2.25cm] (in) {\textbf{Pinyin \& Touch}\\Key Stream\\{\scriptsize (Q26 / T9 / Shuangpin)}};

  \node[stage, right=5.5mm of in, minimum width=3.45cm] (lat) {\textbf{Stage 1: Two-Bucket}\\{\textbf{Syllable Lattice}}\\{\scriptsize Exact $Q_{\text{clean}}$ $\parallel$ Typo $Q_{\text{err}}$}};

  \node[neural, right=6.5mm of lat, yshift=0.72cm, minimum width=4.85cm] (fwd) {\textbf{Stage 2A: Prefix-Tree \texttt{INT8} Transformer}\\{\scriptsize Cached Left \texttt{KV} + BFS Tree \texttt{GEMM} + $\widehat{\log Z}$ Head}};

  \node[neural, right=6.5mm of lat, yshift=-0.72cm, minimum width=4.85cm] (bwd) {\textbf{Stage 2B: Backward Right-Context Scorer}\\{\scriptsize Cursor-Right Fluency ($C_{\text{right}}$ / Clause-End Prior)}};

  \node[guard, right=6.5mm of fwd, yshift=-0.72cm, minimum width=3.20cm, minimum height=2.62cm] (ltr) {\textbf{Stage 2C: Monotonic}\\{\textbf{Rank Combiner}}\\[3pt]{\scriptsize $\bullet$ Spatial \& Multi-$n$-gram}\\{\scriptsize $\bullet$ $\Delta_{\text{ctx}}$, $\Delta_{\text{BOS}}$ \& Seam LL}\\{\scriptsize $\bullet$ Right-Context Score}\\{\scriptsize $\bullet$ Non-Negative Weights}};

  \node[draw=slate!70, dashed, rounded corners=3pt, fill=softgray!60, inner xsep=9pt, inner ysep=4.5pt, anchor=north] (mmap) at ($(in.west |- bwd.south)!0.5!(ltr.east |- bwd.south)+(0,-4.5mm)$) {\scriptsize \textbf{Read-Only \texttt{mmap} Tables ($53.34\text{ MiB}$ file-backed, $<582\text{ KiB}$ dirty heap):} Install-Time Verification + $14\,\mu\text{s}$ Cold-Start Receipt Check};

  \draw[arr] (in) -- (lat);
  \draw[arr] (lat.east) -- ++(3mm,0) |- (fwd.west);
  \draw[arr] (lat.east) -- ++(3mm,0) |- (bwd.west);
  \draw[arr] (fwd.east) -| ([xshift=-3mm]ltr.west |- fwd.east) -- (ltr.west |- fwd.east);
  \draw[arr] (bwd.east) -| ([xshift=-3mm]ltr.west |- bwd.east) -- (ltr.west |- bwd.east);
\end{tikzpicture}%
}
\caption{Pipeline overview. Static lexical graphs and quantized neural weights stay file-backed via read-only \texttt{mmap}, keeping neural reranking heap state at $338\text{ KiB}$ ($<582\text{ KiB}$ total) and median per-keystroke reranking latency at $0.14\text{ ms}$ ($0.29\text{ ms}$ end-to-end).}
\label{fig:arch}
\end{figure*}

Figure~\ref{fig:arch} outlines our standalone C++17 and ARM NEON decoding pipeline. All lexical graphs and per-channel \texttt{INT8} weights are page-mapped read-only from disk with install-time validation receipts, while Stage~1 splits its Viterbi beam into separate exact ($Q_{\text{clean}}$) and fault-tolerant ($Q_{\text{err}}$) buckets so noisy expansions do not displace exact multi-word prefixes. Stage~2 then rescores lattice candidates with a causal character Transformer that replaces full-vocabulary softmax with a learned $\widehat{\log Z}$ scalar head~\cite{devlin2014selfnorm,andreas2015selfnorm}, derives zero-pass baseline lift scores from a cached $\langle\textsc{bos}\rangle$ table, persists left-context \texttt{KV} states across keystrokes, folds candidate prefixes into a bounded breadth-first tree~\cite{miao2024specinfer,cai2024medusa} executed in one NEON \texttt{INT8} \texttt{GEMM} call, and merges bidirectional and lexical features through a monotonic combiner~\cite{you2017monotonic}.

\section{Zero-Copy Runtime and Two-Bucket Lattice}
\label{sec:lattice}

\subsection{Page-Mapped Assets and Install Receipts}
To keep dirty memory near zero, the decoder does not unpack dictionaries, syllable graphs, $n$-gram tables, or neural weights onto the heap. Build scripts lay out all immutable structures into aligned binary images mounted directly via read-only \texttt{mmap(PROT\_READ, MAP\_PRIVATE)}, using \texttt{POSIX\_MADV\_WILLNEED} on hot root pages. Clean file-backed pages live in the OS page cache and can be reclaimed under memory pressure without charging the extension's dirty-page quota, so mounting $53.34\text{ MiB}$ of tables adds negligible resident heap.

Mounting external files directly inside an extension still requires integrity checks against interrupted updates, but hashing tens of megabytes on every keyboard popup would exceed a $16.6\text{ ms}$ frame. Instead, full digest, alignment, and offset-bound checks run asynchronously on a background queue when assets are installed, writing a small receipt tied to file metadata and cryptographic identity. Subsequent cold starts verify that receipt in $14\,\mu\text{s}$ before binding pointers.

\subsection{Separating Exact and Typo Beams}
As keys arrive, Stage~1 builds a syllable segmentation lattice combining 2D touch likelihoods with multi-granular $n$-gram transitions. Supporting fast blind typing means admitting neighbor-key substitutions, adjacent transpositions, and omitted letters alongside zero-edit syllable arcs.

When exact and edited arcs share one Viterbi beam, high-fanout edits routinely crowd out valid multi-word exact prefixes. Substituting a common onset letter in 26-key Pinyin or expanding 9-key T9 digit combinations often yields high-frequency single-word unigrams that outscore the first two syllables of a legitimate longer phrase, evicting the exact path before its disambiguating tail is typed.

We avoid this by giving each lattice column two separate buckets with independent pruning thresholds. The exact bucket $Q_{\text{clean}}$ accepts only zero-edit syllable arcs (including valid abbreviated onset sequences) and prunes strictly relative to that column's best exact score $s^*_{\text{exact}}$. No typo hypothesis, however common its unigram, can evict a path from $Q_{\text{clean}}$. The typo bucket $Q_{\text{err}}$ holds spatial-edit and recovery arcs under its own quota and a microsecond wall-clock cap. Only when an input string admits no valid exact parse ($Q_{\text{clean}} = \emptyset$) does the column hand its full quota over to $Q_{\text{err}}$.

\section{Prefix-Tree INT8 Character Transformer}
\label{sec:transformer}

Stage~1 narrows the lattice to $K$ candidates $\mathcal{C} = \{c^{(1)}_{1:L_1}, \dots, c^{(K)}_{1:L_K}\}$. Stage~2A rescores $\mathcal{C}$ conditioned on the committed clause text $C_{\text{left}}$ using a shallow causal character Transformer over vocabulary $V$ and hidden width $d$.

\subsection{Per-Channel INT8 Quantization}
Each Transformer block uses pre-attention RMSNorm~\cite{zhang2019rmsnorm}, causal self-attention with RoPE~\cite{su2024roformer}, and a SwiGLU feed-forward layer~\cite{shazeer2020glu}. Linear weights and embeddings are quantized offline to symmetric per-output-channel \texttt{INT8} tensors with \texttt{FP32} row scales $s_{w,r}$ ($4.68\text{ MiB}$ via \texttt{mmap}). At runtime, each token vector $\mathbf{x} \in \mathbb{R}^d$ is quantized dynamically before projection:
\begin{equation}
  s_x = \frac{\max_{1 \le i \le d} |x_i|}{127}, \quad q_i = \operatorname{clamp}\!\left(\left\lfloor \frac{x_i}{s_x} \right\rceil, -127, 127\right),
  \label{eq:quant}
\end{equation}
so projections reduce to integer dot products rescaled once per output row by $s_x \cdot s_{w,r}$.

\subsection{Regressing \texorpdfstring{$\log Z$}{Log-Z} Instead of Full Softmax}
Normally, obtaining $\log P(v \mid \mathbf{h}_t)$ from the final normalized state $\mathbf{h}_t \in \mathbb{R}^d$ requires computing logits over every $u \in V$ to evaluate $\log Z(\mathbf{h}_t) = \log \sum_{u \in V} \exp(\mathbf{w}_u^\top \mathbf{h}_t + b_u)$. Candidate reranking does not sample from $V$, however; it only evaluates probabilities at the specific characters $v = c^{(k)}_\ell$ already present in $\mathcal{C}$.

Following self-normalized language modeling~\cite{devlin2014selfnorm,andreas2015selfnorm}, we add a small two-layer residual head ($d \to d_z \to 1$, $d_z \ll |V|$) trained to predict $\widehat{\log Z}(\mathbf{h}_t)$ directly from $\mathbf{h}_t$. Scoring any candidate character $v \in V$ then reduces to a single quantized row dot product minus that scalar:
\begin{equation}
  \log \hat{P}(v \mid \mathbf{h}_t) = \left(s_{w,v} s_h \sum_{i=1}^{d} W_{\text{out}}[v,i]\, q_{h,i} + b_v\right) - \widehat{\log Z}(\mathbf{h}_t).
  \label{eq:logz}
\end{equation}
Per-character output work drops from $O(|V|\cdot d)$ to $O(d + d \cdot d_z)$, shrinking output-layer arithmetic by over two orders of magnitude.

\subsection{BOS-Baseline Lift Without Extra Passes}
Raw log-likelihood $\sum_{\ell=1}^{L} \log \hat{P}(c_\ell \mid C_{\text{left}}, c_{<\ell})$ favors candidates made of very common characters even when they clash with $C_{\text{left}}$. To factor out character frequency with zero forward passes during typing, session initialization runs one step on $\langle\textsc{bos}\rangle$ and caches the $|V|$-entry table $u[v] = \log \hat{P}(v \mid \langle\textsc{bos}\rangle)$ (${\sim}0.59\text{ ms}$, for a total cold \texttt{mmap} + bind time of $0.60\text{ ms}$). Alongside total log-likelihood, length-normalized mean log-likelihood, and worst-seam log-likelihood $\min_{1 \le \ell \le L} \log \hat{P}(c_\ell \mid C_{\text{left}}, c_{<\ell})$ (which catches awkward multi-word joins), each candidate $c_{1:L}$ gets two baseline-subtracted scores:
\begin{align}
  \Delta_{\text{ctx}}(c_1 \mid C_{\text{left}}) &= \log \hat{P}(c_1 \mid C_{\text{left}}) - u[c_1], \label{eq:ctxlift}\\
  \Delta_{\text{BOS}}(c_{1:L} \mid C_{\text{left}}) &= \sum_{\ell=1}^{L} \Big(\log \hat{P}(c_\ell \mid C_{\text{left}}, c_{<\ell}) - u[c_\ell]\Big). \label{eq:boslift}
\end{align}
Note that $u[c_\ell]$ conditions on $\langle\textsc{bos}\rangle$ rather than on the context-free intra-word prefix $c_{<\ell}$ (evaluating $\log P(c_\ell \mid c_{<\ell})$ for $\ell \ge 2$ would cost a second Transformer pass) or on a corpus-wide unigram marginal. Thus $\Delta_{\text{BOS}}$ is not true sequence-level mutual information $\operatorname{PMI}(c_{1:L}; C_{\text{left}})$: $\Delta_{\text{ctx}}$ isolates left-context promotion on the first character $c_1$, while $\Delta_{\text{BOS}}$ measures combined left-context fit and internal character cohesion relative to sentence-initial priors.

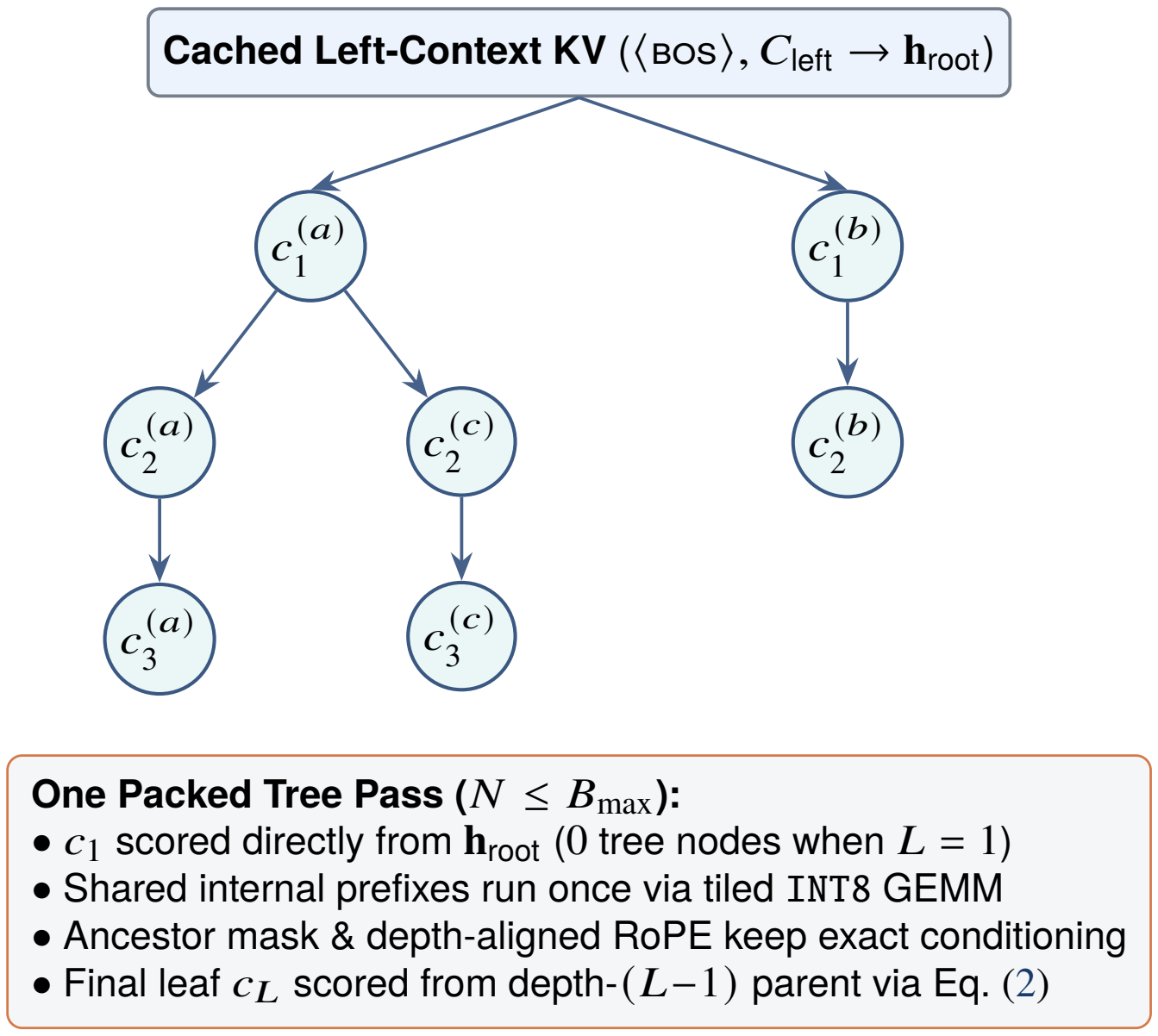
\begin{figure}[t]
\centering
\resizebox{\columnwidth}{!}{%
\begin{tikzpicture}[
    font=\scriptsize\sffamily,
    tnode/.style={circle, draw=navy!85, fill=softteal, line width=0.6pt, minimum size=5.6mm, inner sep=0.5pt},
    cnode/.style={rectangle, rounded corners=2pt, draw=slate!80, fill=softblue, line width=0.55pt, minimum height=5.2mm, inner sep=2.5pt},
    arr/.style={-{Stealth[length=1.7mm,width=1.3mm]}, line width=0.55pt, draw=navy!80}
]
  \node[cnode] (ctx) {\textbf{Cached Left-Context KV} ($\langle\textsc{bos}\rangle, C_{\text{left}} \to \mathbf{h}_{\text{root}}$)};

  \node[tnode, below=5.5mm of ctx, xshift=-16mm] (n0) {$c^{(a)}_1$};
  \node[tnode, below=5.5mm of ctx, xshift=16mm] (n1) {$c^{(b)}_1$};

  \node[tnode, below=5mm of n0, xshift=-9mm] (n2) {$c^{(a)}_2$};
  \node[tnode, below=5mm of n0, xshift=9mm] (n3) {$c^{(c)}_2$};
  \node[tnode, below=5mm of n1, xshift=0mm] (n4) {$c^{(b)}_2$};

  \node[tnode, below=5mm of n2] (n5) {$c^{(a)}_3$};
  \node[tnode, below=5mm of n3] (n6) {$c^{(c)}_3$};

  \draw[arr] (ctx.south) -- (n0.north);
  \draw[arr] (ctx.south) -- (n1.north);
  \draw[arr] (n0) -- (n2);
  \draw[arr] (n0) -- (n3);
  \draw[arr] (n1) -- (n4);
  \draw[arr] (n2) -- (n5);
  \draw[arr] (n3) -- (n6);

  \node[draw=warmorange!80, fill=softgray, rounded corners=2.5pt, align=left, inner sep=4pt, anchor=north] (gemm) at ($(n5.south -| ctx.center)+(0,-3.5mm)$) {
    \textbf{One Packed Tree Pass ($N \le B_{\max}$):}\\
    $\bullet$ $c_1$ scored directly from $\mathbf{h}_{\text{root}}$ ($0$ tree nodes when $L=1$)\\
    $\bullet$ Shared internal prefixes run once via tiled \texttt{INT8} GEMM\\
    $\bullet$ Ancestor mask \& depth-aligned RoPE keep exact conditioning\\
    $\bullet$ Final leaf $c_L$ scored from depth-$(L{-}1)$ parent via Eq.~\eqref{eq:logz}
  };
\end{tikzpicture}%
}
\caption{Candidate prefix-tree folding over cached left-context \texttt{KV}. Because $c_1$ is scored from $\mathbf{h}_{\text{root}}$ and final character $c_L$ is not fed back into the Transformer layers, a length-$L$ candidate adds at most $L-1$ tree nodes.}
\label{fig:prefixtree}
\end{figure}

\subsection{Cross-Keystroke KV Reuse and Prefix-Tree GEMM}
\label{sec:prefixtree}

With the output softmax gone, backbone projections dominate runtime. Two properties of interactive composition cut those projections down (Figure~\ref{fig:prefixtree}).

First, as a user taps through an uncommitted syllable string, the committed text $C_{\text{left}}$ before the cursor stays fixed across consecutive keystrokes. Keeping the key/value projections of $(\langle\textsc{bos}\rangle, C_{\text{left}})$ and root state $(\mathbf{h}_{\text{root}}, \widehat{\log Z}_{\text{root}})$ in a $96\text{ KiB}$ buffer (within Stage~2A's $338\text{ KiB}$ total heap state alongside tree \texttt{KV} slots and the $\langle\textsc{bos}\rangle$ table) avoids re-encoding $C_{\text{left}}$ on keystrokes $2, \dots, T$. At sentence start ($C_{\text{left}} = \emptyset$), the cached $\langle\textsc{bos}\rangle$ state covers keystroke $1$ too.

Second, a length-$L$ candidate $c_{1:L}$ only needs hidden states for its first $L-1$ characters: $c_1$ is scored directly from $\mathbf{h}_{\text{root}}$, and final character $c_L$ is just a row dot product against the depth-$(L-1)$ hidden state. Single-character candidates ($L=1$) need zero Transformer steps; two-character words ($L=2$) need one step on $c_1$, shared across all candidates starting with that character. We insert the internal prefixes $c^{(k)}_{1:L_k-1}$ of all $K$ candidates in breadth-first order into a tree of $N \le B_{\max}$ nodes~\cite{miao2024specinfer,cai2024medusa}. Each node tracks its RoPE position after $C_{\text{left}}$ and an attention mask covering $C_{\text{left}}$ plus its own ancestors. All $N$ nodes then run together in one packed forward pass via register-tiled ARM NEON \texttt{INT8} \texttt{GEMM}, streaming each weight row once from cache across the entire tree.

To bound worst-case latency on long multi-word candidates, internal tree size is capped at $B_{\max}$. Breadth-first insertion populates shallow prefix depths ($\ell = 1, 2, \dots$) across all candidates first; if $B_{\max}$ runs out mid-layer, remaining slots follow Stage-1 Viterbi rank. Any deeper suffix transitions beyond $B_{\max}$ reuse the hidden state of their deepest allocated ancestor $(C_{\text{left}}, c_{1:\ell^*})$ and still evaluate Eq.~\eqref{eq:logz} at every remaining character, preserving full candidate length $L_k$ and comparable log-probability totals.

\section{Cursor-Right Context and Rank Fusion}
\label{sec:fusion}

When a user moves the cursor back inside an existing sentence to insert or replace a word, left context alone misses collocational constraints from the text $C_{\text{right}}$ after the cursor. Stage~2B adds a small (${\sim}0.73\text{ MiB}$ read-only \texttt{mmap}) quantized backward scorer measuring right-boundary transition fluency into $C_{\text{right}}$ (or clause-end priors when $C_{\text{right}}$ is empty).

Stage~2C combines Stage-1 spatial-touch and $n$-gram scores, the five Stage-2A forward Transformer features, Stage-2B right-context fluency, and bounded user-lexicon priors through a small residual ranking network with non-negative monotonic weights on all likelihood inputs~\cite{you2017monotonic}. With all other features held fixed, increasing a spatial-touch or language-model likelihood cannot lower a candidate's combined score. This monotonicity constraint limits unintended interactions between lexical and neural features while operating purely on continuous scores without memorizing candidate IDs.

\section{Empirical Evaluation}
\label{sec:eval}

We compile the C++17 runtime with Apple Clang (\texttt{-O3}) and measure memory footprint and single-threaded CPU latency on Apple Silicon using a monotonic microsecond clock after cache warm-up. Controlled accuracy ablations run on held-out utterances physically isolated from lexicon and model construction (zero sentence overlap).

\subsection{Memory Footprint and Per-Keystroke Latency}

\begin{table}[t]
\centering
\caption{Resource footprint and per-keystroke latency across pipeline stages on Apple Silicon ($2,691$ natural utterances, $23,600$ keystrokes; $1\text{ MiB} = 2^{20}\text{ B}$).}
\label{tab:footprint}
\resizebox{\columnwidth}{!}{%
\begin{tabular}{@{}lrrrr@{}}
\toprule
\textbf{Pipeline Stage / Component} & \textbf{\texttt{mmap} Size} & \textbf{Dirty Heap} & \textbf{P50 (ms)} & \textbf{P95 (ms)} \\
\midrule
Stage 1: Two-Bucket Syllable Lattice    & $44.36\text{ MiB}$ & $<180\text{ KiB}$ & $0.14$ & $1.38$ \\
Stage 1.5: Bounded Typo-Edit Refiner$^\dagger$ & $0.05\text{ MiB}$  & $<16\text{ KiB}$  & $0.00$ & $1.45$ \\
Stage 2A: Prefix-Tree \texttt{INT8} Transformer & $4.68\text{ MiB}$  & $338\text{ KiB}$  & $0.14$ & $0.37$ \\
Stage 2B: Backward \texttt{INT8} Scorer & $0.73\text{ MiB}$  & $<32\text{ KiB}$  & $<0.01$ & $0.01$ \\
Stage 2C: Monotonic Combiner \& Tables  & $3.52\text{ MiB}$  & $<16\text{ KiB}$  & $0.01$ & $0.02$ \\
\midrule
\textbf{End-to-End Decoding Pipeline}   & $\mathbf{53.34\text{ MiB}}$ & $\mathbf{<582\text{ KiB}}$ & $\mathbf{0.29}$ & $\mathbf{2.83}$ \\
\bottomrule
\multicolumn{5}{@{}l}{\scriptsize $^\dagger$Runs only on noisy multi-syllable inputs ($\le 3.5\text{ ms}$ cap); skipped ($0.00\text{ ms}$) on clean prefixes.}
\end{tabular}%
}
\end{table}

Across $2,691$ utterances ($23,600$ keystrokes, Table~\ref{tab:footprint}), keeping all $53.34\text{ MiB}$ of graphs, backoff tables, and quantized weights file-backed via \texttt{mmap} holds active heap usage below $582\text{ KiB}$ ($<0.75\text{ MiB}$ kernel \texttt{phys\_footprint} delta, with $338\text{ KiB}$ in Stage~2A). Median end-to-end latency is $0.29\text{ ms}$; Stage~2A takes $0.14\text{ ms}$ at the median because single-syllable steps allocate zero internal tree nodes. Tail P95 latency ($2.83\text{ ms}$) comes mainly from the gated Stage~1.5 typo refiner on the most ambiguous $5\%$ of multi-syllable inputs, whereas Stage~2A P95 is $0.37\text{ ms}$.

\subsection{Operator Speedup and Equal-Budget Baselines}

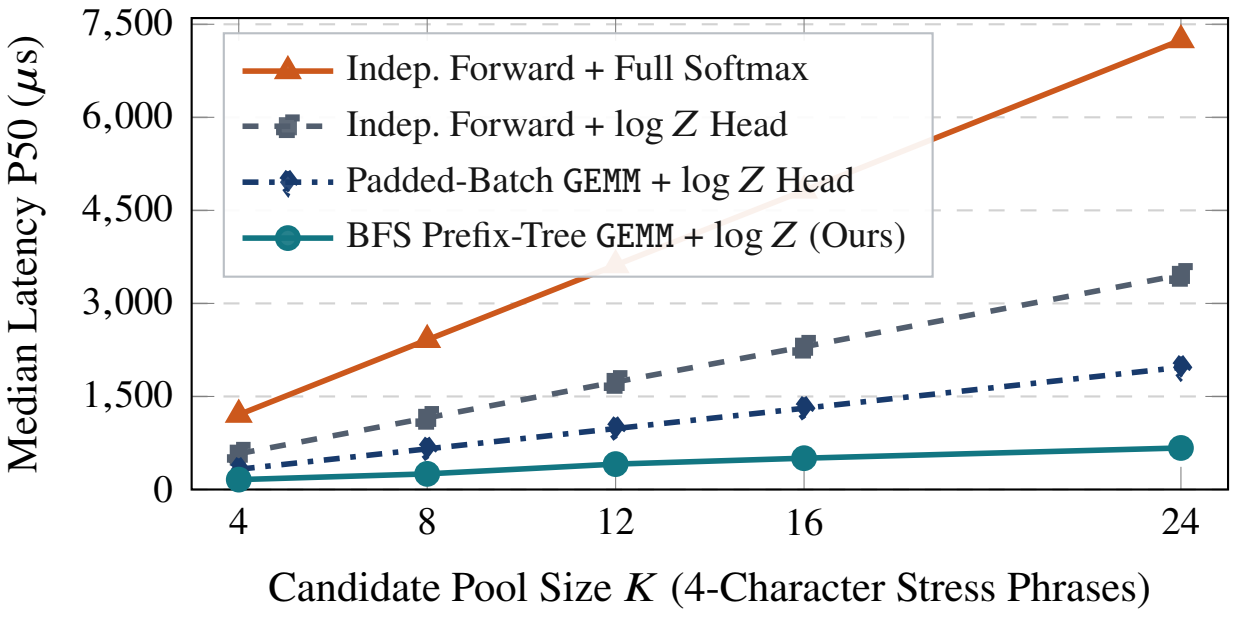
\begin{figure}[t]
\centering
\begin{tikzpicture}
\begin{axis}[
    width=0.96\columnwidth,
    height=4.70cm,
    xlabel={\footnotesize Candidate Pool Size $K$ (4-Character Stress Phrases)},
    ylabel={\footnotesize Median Latency P50 ($\mu$s)},
    xmin=3, xmax=25,
    ymin=0, ymax=7600,
    xtick={4,8,12,16,24},
    ytick={0,1500,3000,4500,6000,7500},
    ymajorgrids=true,
    grid style={dashed, gray!35},
    tick label style={font=\scriptsize},
    legend style={font=\scriptsize, at={(0.03,0.97)}, anchor=north west, draw=slate!40, fill=white, fill opacity=0.92, cells={anchor=west}},
    every axis plot/.append style={line width=1.05pt}
]
  \addplot[color=warmorange, mark=triangle*, mark size=2.0pt] coordinates {
    (4, 1205.9) (8, 2412.1) (12, 3616.9) (16, 4820.0) (24, 7244.5)
  };
  \addlegendentry{Indep.\ Forward + Full Softmax}

  \addplot[color=slate, mark=square*, mark size=1.7pt, dashed] coordinates {
    (4, 577.4) (8, 1154.9) (12, 1733.7) (16, 2301.6) (24, 3459.6)
  };
  \addlegendentry{Indep.\ Forward + $\log Z$ Head}

  \addplot[color=navy, mark=diamond*, mark size=2.0pt, dashdotted] coordinates {
    (4, 326.1) (8, 655.0) (12, 982.7) (16, 1309.6) (24, 1969.6)
  };
  \addlegendentry{Padded-Batch \texttt{GEMM} + $\log Z$ Head}

  \addplot[color=tealaccent, mark=*, mark size=1.9pt] coordinates {
    (4, 159.3) (8, 252.0) (12, 409.5) (16, 504.7) (24, 669.8)
  };
  \addlegendentry{BFS Prefix-Tree \texttt{GEMM} + $\log Z$ (Ours)}
\end{axis}
\end{tikzpicture}
\caption{Neural reranking latency ($\mu\text{s}$, warm 12-character left-context \texttt{KV}) across $K \in \{4,8,12,16,24\}$ four-character phrases sharing syllable prefixes. The $\log Z$ head ($2.09\times$), padded-batch \texttt{INT8} \texttt{GEMM} ($1.76\times$), and BFS tree folding with leaf exclusion ($2.94\times$) give a combined $10.82\times$ speedup at $K=24$.}
\label{fig:microbench}
\end{figure}

\begin{table*}[t]
\centering
\caption{Single-thread Apple Silicon comparison against equal-budget (${\sim}4.68\text{ MiB}$ \texttt{INT8}) neural baselines and ONNX Runtime on the exact 12-character left-context workloads of Figure~\ref{fig:microbench} and Table~\ref{tab:kv_tree}.}
\label{tab:equal_budget}
\resizebox{\textwidth}{!}{%
\begin{tabular}{@{}lrrrrc@{}}
\toprule
\textbf{Equal-Budget (${\sim}4.68\text{ MiB}$ \texttt{INT8}) Inference Scheme} & \textbf{Dirty RAM} & \textbf{Cold Init} & \textbf{16-Cand Lattice P50 (P95)} & \textbf{24-Phrase Stress P50} & \textbf{Direct Context KV} \\
\midrule
ONNX Runtime CPU (\texttt{INT8}, Padded Batch + Full Softmax)~\cite{onnxruntime2021} & $26.0\text{ MiB}$ & $23.70\text{ ms}$ & $1,434.1\,(1,531.8)\,\mu\text{s}$ & $2,125.7\,\mu\text{s}$ & Yes \\
ONNX Runtime CPU (\texttt{INT8}, Padded Batch + $\log Z$ Head)                       & $25.0\text{ MiB}$ & $23.70\text{ ms}$ & $822.6\,(896.1)\,\mu\text{s}$     & $1,209.1\,\mu\text{s}$ & Yes \\
Standalone NEON \texttt{INT8} Transformer (Padded Batch + $\log Z$, No Tree)         & $338\text{ KiB}$  & $0.60\text{ ms}$  & $1,303.2\,(1,403.6)\,\mu\text{s}$ & $1,969.6\,\mu\text{s}$ & Yes \\
Standalone NEON \texttt{INT8} Causal \texttt{GRU} (Padded Batch + $\log Z$, No Tree) & $212\text{ KiB}$  & $0.48\text{ ms}$  & $961.3\,(1,044.4)\,\mu\text{s}$   & $1,452.5\,\mu\text{s}$ & No (recurrent state) \\
Standalone NEON \texttt{INT8} Causal \texttt{GRU} (Level-BFS Tree + Leaf-Excl + $\log Z$) & $212\text{ KiB}$ & $0.48\text{ ms}$ & $221.7\,(243.2)\,\mu\text{s}$ & $550.1\,\mu\text{s}$ & No (recurrent state) \\
\textbf{Ours: Standalone NEON \texttt{INT8} Transformer (BFS Tree + Leaf-Excl + $\log Z$)} & $\mathbf{338\text{ KiB}}$ & $\mathbf{0.60\text{ ms}}$ & $\mathbf{287.0\,(312.2)\,\mu\text{s}}$ & $\mathbf{669.8\,\mu\text{s}}$ & \textbf{Yes (full clause KV)} \\
\bottomrule
\multicolumn{6}{@{}l}{\scriptsize Note: Padded-batch baselines pad mixed-length $[1..4]$-character 16-candidate pools to $[16 \times 4]$; natural conversational typing on our pipeline averages $140\,\mu\text{s}$ P50.}
\end{tabular}%
}
\end{table*}

While natural typing averages $0.14\text{ ms}$ ($140\,\mu\text{s}$) median Stage-2A latency across mixed single- and multi-syllable steps, we also benchmark two fixed multi-character workloads with a warm 12-character left context: realistic 16-candidate mixed-length ($[1..4]$-character) lattice pools and 24-candidate four-character stress pools. Running our $4.68\text{ MiB}$ \texttt{INT8} Transformer (with warm \texttt{KV} inputs and the $\log Z$ head) inside ONNX Runtime CPU~\cite{onnxruntime2021} allocates $25.0$--$26.0\text{ MiB}$ of dirty \texttt{phys\_footprint} for graph arenas and unpacked execution buffers, consuming roughly half of a typical extension memory budget before loading any dictionary (Table~\ref{tab:equal_budget}). Cold session creation takes $23.70\text{ ms}$ ($>16.6\text{ ms}$ frame), and 16-candidate scoring takes $822.6$--$1,434.1\,\mu\text{s}$, or $2.87\times$--$5.00\times$ slower than our direct \texttt{mmap} runtime ($287.0\,\mu\text{s}$ P50 on the same 16-candidate pool; $0.60\text{ ms}$ cold bind comprising $14\,\mu\text{s}$ receipt check and $0.59\text{ ms}$ $\langle\textsc{bos}\rangle$ setup).

Breaking down the C++ operator speedup on the 24-phrase four-character stress pool ($K=24$, Figure~\ref{fig:microbench}), the $\log Z$ head cuts per-candidate scoring by $2.09\times$ ($7,244.5 \to 3,459.6\,\mu\text{s}$), and 4-way NEON \texttt{INT8} padded-batch \texttt{GEMM} lowers it another $1.76\times$ to $1,969.6\,\mu\text{s}$. Folding prefixes into a BFS tree and excluding leaf characters adds a $2.94\times$ speedup ($1,969.6 \to 669.8\,\mu\text{s}$, $10.82\times$ combined). On the 16-candidate mixed-length lattice pool, tree folding outperforms rectangular $[16 \times 4]$ batching by $4.54\times$ ($1,303.2 \to 287.0\,\mu\text{s}$) because short candidates avoid wasted padding arithmetic.

We also evaluate an equal-budget ($4.68\text{ MiB}$) hand-vectorized NEON \texttt{INT8} multi-layer causal \texttt{GRU}. Under rectangular padded batching, the \texttt{GRU} takes $961.3\,\mu\text{s}$ on 16-candidate pools ($3.35\times$ slower than our tree Transformer). When equipped with the same level-order BFS tree sharing and leaf exclusion, however, the \texttt{GRU} reaches $221.7\,\mu\text{s}$ on 16-candidate pools ($550.1\,\mu\text{s}$ at $K=24$), retaining a $65.3\,\mu\text{s}$ latency advantage over our single-pass tree Transformer ($287.0\,\mu\text{s}$). Packing all tree nodes into one \texttt{GEMM} narrows the multi-head attention overhead to within $65.3\,\mu\text{s}$ while preserving direct token-level attention over every cached character in $C_{\text{left}}$, rather than compressing left context into a single recurrent vector.

\begin{table}[t]
\centering
\caption{Left-context \texttt{KV}-cache speedup (top, 12-character committed clause on the workloads of Figure~\ref{fig:microbench} and Table~\ref{tab:equal_budget}) and bounded tree fidelity vs.\ unbounded scoring on 16-candidate mixed-length pools (bottom).}
\label{tab:kv_tree}
\resizebox{\columnwidth}{!}{%
\begin{tabular}{@{}lrrr@{}}
\toprule
\textbf{Workload Configuration} & \textbf{Cold KV ($\mu$s)} & \textbf{Warm KV ($\mu$s)} & \textbf{Speedup} \\
\midrule
4-Phrase Stress Pool ($K=4$)            & $375.1$ & $159.3$ & $2.35\times$ \\
16-Candidate Mixed-Length Lattice Pool  & $502.3$ & $287.0$ & $1.75\times$ \\
24-Phrase Stress Pool ($K=24$, Capped)  & $885.3$ & $669.8$ & $1.32\times$ \\
\midrule
\midrule
\textbf{Bounded Tree Fidelity (16-Cand Lattice Pools)} & \textbf{Top-1 Match} & \textbf{Top-3 Overlap} & \textbf{Char LL MAE} \\
\midrule
Bounded BFS Tree vs.\ Unbounded Exact   & $\mathbf{100.0\%}$ & $\mathbf{100.0\%}$ & $\mathbf{0.000\text{ nat}}$ \\
\bottomrule
\end{tabular}%
}
\end{table}

Reusing 12-character left-context \texttt{KV} states saves a constant ${\sim}215.5\,\mu\text{s}$ prefill pass per keystroke, giving a $2.35\times$ speedup at $K=4$ ($375.1 \to 159.3\,\mu\text{s}$, Table~\ref{tab:kv_tree}), $1.75\times$ on 16-candidate pools ($502.3 \to 287.0\,\mu\text{s}$), and $1.32\times$ at $K=24$ ($885.3 \to 669.8\,\mu\text{s}$). On 16-candidate lattice pools, $B_{\max}$ is not saturated, matching unbounded scoring identically ($100.0\%$ Top-1/Top-3, $0.000\text{ nat}$ MAE).

\subsection{Disambiguation Accuracy and Limitations}

\begin{table}[t]
\centering
\caption{Accuracy against an equal-budget non-autoregressive neural hybrid ($2,691$ isolated utterances), tiered multi-mode ablations ($274$-case suite), and two-bucket anti-hijack tests ($10,881$-case suite).}
\label{tab:ablation}
\resizebox{\columnwidth}{!}{%
\begin{tabular}{@{}lrr@{}}
\toprule
\textbf{Evaluation Metric / Diagnostic Bucket} & \textbf{Baseline} & \textbf{Full Pipeline} \\
\midrule
\multicolumn{3}{@{}l}{\emph{A. Equal-Budget Neural Comparison (Dual-Encoder \texttt{INT8} Hybrid vs.\ Prefix-Tree Transformer)}} \\
Overall Held-Out Top-1 Accuracy ($N=2,691$) & $80.97\%$ & $\mathbf{83.17\%}$ {\scriptsize ($+2.20$)} \\
Mean Reciprocal Rank (MRR)                  & $0.8563$  & $\mathbf{0.8703}$ {\scriptsize ($+0.0140$)} \\
Contrastive Polysemous Disambiguation       & $64.10\%$ & $\mathbf{85.47\%}$ {\scriptsize ($+21.37$)} \\
Abbreviated Pinyin \& Typo Recovery         & $74.80\%$ & $\mathbf{83.20\%}$ {\scriptsize ($+8.40$)} \\
\midrule
\multicolumn{3}{@{}l}{\emph{B. Progressive Tiered Ablation on 16-Category Diagnostic Suite ($N=274$; 9-Key T9 $N=65$)}} \\
All Modes Top-1: Stat.\ + Aux ($0.78\text{ MiB}$) vs.\ Full & $97.08\%$ {\scriptsize ($266/274$)} & $\mathbf{98.54\%}$ {\scriptsize ($+1.46$)} \\
9-Key T9 Top-1: Stat.\ + Aux ($0.78\text{ MiB}$) vs.\ Full  & $90.77\%$ {\scriptsize ($59/65$)}   & $\mathbf{96.92\%}$ {\scriptsize ($+6.15$)} \\
\midrule
\multicolumn{3}{@{}l}{\emph{C. Lattice Bucket Split (Single-Pool Viterbi vs.\ Separate $Q_{\text{clean}} \parallel Q_{\text{err}}$)}} \\
Clean Phrase False-Hijack Count ($N=6,500$) & $18$      & $\mathbf{2}$ {\scriptsize ($-88.9\%$)} \\
9-Key T9 Verb-Complement Recall             & $93.36\%$ & $\mathbf{98.43\%}$ {\scriptsize ($+5.07$)} \\
9-Key T9 Multi-Word Clause Recall           & $79.86\%$ & $\mathbf{87.05\%}$ {\scriptsize ($+7.19$)} \\
10,881-Case Stress Suite Total Recall       & $87.57\%$ & $\mathbf{89.51\%}$ {\scriptsize ($+1.94$)} \\
\bottomrule
\end{tabular}%
}
\end{table}

All experiments in Table~\ref{tab:ablation} hold the Stage-1 lexical graph fixed so lexicon coverage does not confound reranking quality. In Panel~A, the baseline is an equal-footprint (${\sim}4.6\text{ MiB}$ \texttt{INT8}) non-autoregressive neural hybrid combining the multi-granular $n$-gram lattice, a quantized dual-encoder context--candidate scorer trained on hard homophone negatives, the $0.73\text{ MiB}$ backward scorer, and a typo discriminator. Replacing that dual-encoder scorer with our causal Prefix-Tree \texttt{INT8} Transformer and monotonic combiner improves overall sentence Top-1 accuracy by $2.20\text{ pp}$ ($80.97\% \to 83.17\%$, $+59$ sentences). On diagnostic subsets of the same evaluation, accuracy rises by $21.37\text{ pp}$ on contrastive homophone/polysemy pairs ($64.10\% \to 85.47\%$) and by $8.40\text{ pp}$ on abbreviated and typo-recovery inputs ($74.80\% \to 83.20\%$).

Panel~B evaluates a separate 16-category multi-mode diagnostic suite ($N=274$ across 26-key, 9-key T9, Shuangpin, abbreviated, and noisy-touch inputs), where statistical $n$-grams and lightweight local/backward scorers ($0.78\text{ MiB}$) both plateau at $97.08\%$ overall ($266/274$) and $90.77\%$ on T9 ($59/65$). Adding Stage~2A causal reranking raises T9 Top-1 to $96.92\%$ ($63/65$, $+6.15\text{ pp}$) and overall Top-1 to $98.54\%$ ($270/274$, $+1.46\text{ pp}$, $100.0\%$ Top-5). In Panel~C, an independent Stage-1 lattice ablation comparing a single mixed Viterbi beam against separate $Q_{\text{clean}}$ and $Q_{\text{err}}$ buckets reduces false hijackings on $6,500$ clean 26-key phrases from $18$ to $2$ ($-88.9\%$) and improves T9 multi-word clause recall by $7.19\text{ pp}$.

Two limitations apply. First, $\widehat{\log Z}(\mathbf{h}_t)$ works well for comparing a small candidate list inside a calibrated monotonic combiner, but open-ended token sampling would still require an exact normalized distribution. Second, unusually long multi-clause candidates that exceed $B_{\max}$ approximate deeper suffix probabilities from truncated prefix ancestors rather than full self-attention.

\section{Related Work}
\label{sec:related}

Statistical Pinyin conversion traditionally relies on noisy-channel syllable lattices over memory-mapped $n$-gram tables~\cite{chen2000pinyin,goodman2002soft,heafield2011kenlm}. Neural sequence-to-sequence models~\cite{zhang2019neuralime} and fine-tuned GPT architectures such as PinyinGPT~\cite{tan2022pinyingpt} substantially improve contextual disambiguation, but their compute cost grows quickly when rescoring combinatorial candidate lists or abbreviated inputs, keeping server-style Transformers off mobile extension CPUs. Commercial mobile keyboards have instead favored small recurrent models such as CIFG-LSTM for next-word prediction and shallow FST rescoring~\cite{hard2018gboard}, or dual-encoder embeddings that collapse left context into one vector.

Our inference design borrows self-normalized partition heads from machine translation~\cite{devlin2014selfnorm,andreas2015selfnorm} and tree-masked causal attention from GPU speculative LLM decoding~\cite{miao2024specinfer,cai2024medusa}, adapting them to single-thread CPU \texttt{INT8} \texttt{GEMM} over \texttt{mmap} weights so causal Transformer reranking fits inside a mobile extension's memory and frame-time limits without general-purpose runtime overhead~\cite{onnxruntime2021}.

\section{Conclusion}
\label{sec:conclusion}

Putting an autoregressive character Transformer inside a mobile keyboard extension is mostly an exercise in removing work that candidate reranking does not actually need. Candidate reranking places much narrower demands on a language model than open-ended generation: the candidate strings are already constrained by the syllable lattice, weights occupy a fixed binary layout on disk, and committed left context remains unchanged across uncommitted keystrokes. Exploiting these properties allows a multi-layer \texttt{INT8} Transformer to score candidate pools in $0.14\text{ ms}$ at the median ($0.29\text{ ms}$ end-to-end) using $338\text{ KiB}$ of neural heap ($<582\text{ KiB}$ total) on a single CPU core. At the 95th percentile ($2.83\text{ ms}$ end-to-end in Table~\ref{tab:footprint}), remaining latency on ambiguous inputs comes primarily from Stage~1 lattice pruning ($1.38\text{ ms}$) and Stage~1.5 fault-tolerant typo refinement ($1.45\text{ ms}$) rather than Transformer inference ($0.37\text{ ms}$), making noisy-input graph search a more immediate optimization target than further shrinking neural runtime.

\bibliographystyle{unsrt}
\bibliography{references}

\end{document}